\RequirePackage[T1]{fontenc}
\documentclass[10pt,conference]{IEEEtran}
\usepackage{cite}
\usepackage{amsmath,amssymb}
\usepackage{booktabs,array,tabularx}
\usepackage{graphicx}
\usepackage{xcolor}
\usepackage[hidelinks]{hyperref}
\usepackage{tikz}
\usepackage{orcidlink}

\usetikzlibrary{arrows.meta}
\newcommand{\bench}{LogLoc-Apache}
\newcommand{\tool}{LogAnchor}
\newcommand{\rerank}{\tool{}-Rerank}
\newcommand{\agent}{\tool{}-Agent}
\newcommand{\answer}[2]{\par\smallskip\noindent\colorbox{black!8}{\parbox{\dimexpr\columnwidth-2\fboxsep}{\textbf{Answer to #1.} #2}}\par\smallskip}

\begin{document}
\title{Traceback to the Future: What Logs Add to\\ LLM-Based Root-Cause Localization}
\author{
\IEEEauthorblockN{Yuvraj Sehgal\,\orcidlink{0009-0002-1980-604X}}
\IEEEauthorblockA{\textit{Department of Computer Science}\\
\textit{Brock University}\\
St.\ Catharines, Ontario, Canada\\
ys19rk@brocku.ca}
\and[\hspace{0.6in}]
\IEEEauthorblockN{Sneh Patel\,\orcidlink{0000-0002-1985-8715}}
\IEEEauthorblockA{\textit{Department of Computer Science}\\
\textit{Brock University}\\
St.\ Catharines, Ontario, Canada\\
sp18oo@brocku.ca}
\and[\hfill\vspace{1em}\break\hspace*{\fill}]
\IEEEauthorblockN{Mahsa Panahandeh\,\orcidlink{0000-0002-6369-8982}}
\IEEEauthorblockA{\textit{School of Electrical Engineering}\\
\textit{and Computer Science}\\
\textit{University of Ottawa}\\
Ottawa, Ontario, Canada\\
mpanahan@uottawa.ca}
\and[\hspace{0.6in}]
\IEEEauthorblockN{Naser Ezzati-Jivan\,\orcidlink{0000-0003-1435-6297}}
\IEEEauthorblockA{\textit{Department of Computer Science}\\
\textit{Brock University}\\
St.\ Catharines, Ontario, Canada\\
nezzatijivan@brocku.ca}
}
\maketitle

\begin{abstract}
When a failure is reported in production, the engineer often has only the issue report, some runtime logs and the source code. The logs seem to point at the culprit, but a log line names the code that \emph{detected} the failure, not the code where it \emph{began}. We ask what logs add to root-cause code localization once a language model can read the report and search the code. We built \bench{}, a benchmark of 1{,}205 fixed bugs from five Apache projects with method-level ground truth, and evaluate on four further datasets, one with human root-cause labels. In most reports whose log lines we can trace, the fix lies outside the method that printed them. A read-only coding agent that searches the source tree is the most accurate method we measured, ahead of retrieval pipelines, Agentless and Pathidea, with three model families. Yet the log lines that reporters paste add no measurable accuracy to it, and tracing them to the statements that printed them gave a gain on a pre-specified sample that did not replicate. Full logs matter when the report is thin: on 480 faults injected into OpenStack, whose reports show only the client's error, the service logs raised top-1 accuracy from 6\% to 48\%, almost entirely through server-side tracebacks. A log-triage skill, tested on faults it was not built on, places the fault among the first three candidates more often, though not at the first rank.
\end{abstract}


\section{Introduction}
A workload asks an OpenStack cloud to attach a storage volume to a new virtual machine, and the request fails because the machine never started. Among some six thousand lines of service logs, the compute service (Nova) reports an \emph{unsupported network-interface type}, and the networking service (Neutron) notes that the network \emph{has no segments} and skips connecting the machine's port. The defect is in neither place: a small Neutron function that looks up the network's segments returned nothing, a fault injected for this study. Every log message points somewhere; none points at the fault.

Engineers face this when a user reports a failure in production. They receive an issue report and a log bundle, but no reproducible execution, and they must find the defective code. Logs are often the first evidence they read~\cite{he2021logsurvey}, and reporters paste them into issues for that reason, yet a study of such user-reported logs found that they often point near the fixed classes rather than at them~\cite{chen2021logsinbugreports}. The logs show where the failure was \emph{detected}, not where it \emph{originated}.

Existing techniques do not close this gap. Spectrum- and test-based fault localization~\cite{wong2016flsurvey}, including recent LLM-based variants such as AutoFL and LLM4FL~\cite{kang2024autofl,rafi2024llm4fl}, needs failing tests and coverage, which do not exist when an issue is first reported. Information-retrieval bug localization ranks files by their similarity to the report~\cite{zhou2012buglocator,saha2013bluir}, and adds stack traces~\cite{wong2014brtracer} or execution paths reconstructed from the logs~\cite{chen2022pathidea} as extra evidence. Log-based diagnosis connects runtime logs to source code~\cite{yuan2010sherlog,xu2009console}, and AIOps tools built on language models diagnose incidents in running services~\cite{wang2024rcagent,chen2024rcacopilot}; COCA reconstructs execution paths from logs and code to explain the root causes of issues in distributed systems~\cite{li2025coca}. None of these returns a ranked list of defective methods from a report and its logs. LLM agents that localize code from GitHub issues, such as Agentless, AutoCodeRover and LocAgent~\cite{xia2024agentless,zhang2024autocoderover,chen2025locagent}, do return such a list, but they are evaluated without runtime logs~\cite{jimenez2024swebench}, and the one public benchmark that pairs reports and logs with the pre-fix code and labelled root causes has 120 bugs~\cite{jiang2026distdebug}. So we do not know what logs actually contribute once a language model can read the report and the code itself.

We call this task \emph{symptom-to-origin localization}, and we ask a simple question about it: \emph{what do logs add?} Our intuition is that log evidence comes in two kinds. The first is the handful of lines a reporter pastes into an issue. The reporter chose these lines after reading them, and usually describes them in the prose as well, so a model that reads the prose and searches the code may gain little from the lines themselves. The second is the logs the reporter never saw, above all server-side tracebacks recorded deep inside the system, which name the functions on the failure path and carry information that no report contains. If this intuition is right, logs help a model in proportion to what the report leaves out, and most of their value lies in tracebacks; hence our title. We study four research questions:

\begin{itemize}
\item \textbf{RQ1 (Root cause beyond symptoms).} How often does the root cause lie outside the code that logged the symptom, and do localizers reach it there?
\item \textbf{RQ2 (End-to-end workflow).} How accurate is a workflow that returns the affected module, a ranked list of methods and an explanation, compared with the strongest available baselines?
\item \textbf{RQ3 (Log-to-code retrieval).} Do the log lines, or links from each line to the statement that printed it, improve localization?
\item \textbf{RQ4 (Noisy and incomplete logs).} Given full, noisy log bundles, when do logs add accuracy, and can a log-triage skill help where they do not point at the fault?
\end{itemize}

\begin{figure}[t]
\centering
\includegraphics[width=\columnwidth]{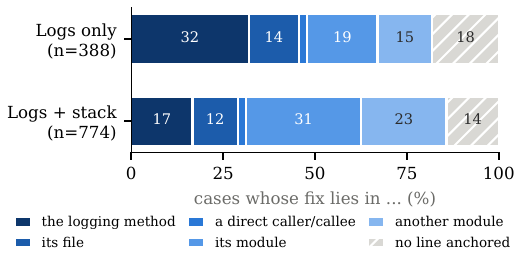}
\caption{Where the fix lies relative to the code that printed the reported log lines (\bench{} bugs with method ground truth; ``anchored'': the printing statement was found). A bug whose fixed methods fall into several categories counts in the closest one, in legend order.}
\label{fig:fixvs}
\end{figure}

To answer them, we compare a read-only coding agent, which searches the source tree on its own, with retrieval pipelines in which a model reranks a list of candidate methods, and with two published baselines, Agentless~\cite{xia2024agentless} and Pathidea~\cite{chen2022pathidea}. We run one primary model and check the main results with two other model families; the main comparisons were fixed before they were run. We evaluate these methods on a benchmark we built, \bench{}: 1{,}205 fixed bugs from five Apache Software Foundation projects (Hadoop Common, HDFS, YARN, MapReduce and Kafka), each with the report text as it stood at the fix, its log lines, the pre-fix source snapshot and the methods the fix changed. We also evaluate on four existing datasets that cover what our benchmark lacks: human root-cause labels~\cite{jiang2026distdebug}, reproduced failures~\cite{pan2024anduril}, failing-test logs~\cite{saha2018bugsjar}, and injected OpenStack faults~\cite{cotroneo2019bad} whose reports show only the client's error and whose logs cover every service. This paper makes four contributions:

\begin{itemize}
\item \textbf{Data for log-guided localization.} \bench{}, with strata for pasted stack traces and for reports that already name the faulty class, evaluated together with four external datasets that add human labels, reproduced failures, test logs and full service logs (Section~\ref{sec:design}).
\item \textbf{Root causes lie beyond the logged symptom.} In 61\% of the log-only reports whose lines we can trace, the fix is outside the method that printed them (Figure~\ref{fig:fixvs}). Pipelines that rerank a fixed candidate list cannot reach many of these fixes; an agent that searches the code can (Section~\ref{sec:rq1}).
\item \textbf{A workflow that beats the strongest baselines we could run.} The read-only agent ranks a fixed method first for 58\% of the test bugs, against 49\% for the reranking pipelines. It is also ahead of Agentless and Pathidea, keeps its lead with Gemini and Claude (73\% with Claude Opus 5.5), and keeps its lead among the first three against human root-cause labels (Section~\ref{sec:rq2}).
\item \textbf{What logs add.} The log lines pasted in reports, and links to the statements that printed them, gave the models no detectable gain; they help keyword retrieval by bringing the fix into the candidate list (Section~\ref{sec:rq3}). Full logs help when the report is thin: on the OpenStack faults they raised top-1 accuracy from 6\% to 48\%, mostly through tracebacks, against 35\% for ranking traceback frames without a model. A log-triage skill put the fault among the first three candidates more often on held-out faults, 65\% against 59\%, though not at the first rank (Section~\ref{sec:rq4}).
\end{itemize}

The workflow builds on current agent practice rather than a new search algorithm; what we add is the evidence of when it works and what the logs contribute, and a log-triage skill for the case where they do not point at the fault. Section~\ref{sec:related} reviews related work, Section~\ref{sec:approach} presents the approach, Section~\ref{sec:design} the evaluation design and Section~\ref{sec:results} the answers to the four questions. Section~\ref{sec:discussion} discusses implications for practitioners and threats to validity, and Section~\ref{sec:conclusion} concludes with future work.

\section{Related Work}\label{sec:related}
\textbf{Bug localization from reports and logs.} Information-retrieval bug localization ranks source files by their textual similarity to a bug report~\cite{zhou2012buglocator,saha2013bluir} and uses stack traces as extra evidence~\cite{wong2014brtracer}. Chen et al.\ studied the logs users attach to bug reports and found that they often point near, but not at, the fixed classes~\cite{chen2021logsinbugreports}, and Pathidea reconstructs execution paths from those logs and adds them to a file ranking~\cite{chen2022pathidea}. These techniques rank files rather than methods, and they treat logs as text or paths, not as evidence that a model reads together with the code. \bench{} shares its projects with these studies and adds the pre-fix snapshot, method-level ground truth, report text as of the fix, and strata for stack traces and named classes.

\textbf{LLM-based fault localization and agents.} Language models now localize faults from failing tests and coverage, as in AutoFL and LLM4FL~\cite{kang2024autofl,rafi2024llm4fl}, building on decades of spectrum-based techniques~\cite{wong2016flsurvey}; such inputs do not exist when an issue is first reported. For GitHub issues, Agentless localizes files and functions in a fixed pipeline~\cite{xia2024agentless}, while AutoCodeRover and LocAgent let an agent explore the repository, guided by code structure~\cite{zhang2024autocoderover,chen2025locagent}. These tools are evaluated on SWE-bench and its multilingual successor~\cite{jimenez2024swebench,zan2025multiswebench}, whose issues carry few runtime logs and whose tasks end in a patch rather than a diagnosis. Our workflow adopts this agent practice and asks what runtime logs add to it.

\textbf{Log-based diagnosis and root-cause analysis.} Earlier work mined console logs to detect problems~\cite{xu2009console}, connected error logs to source code to infer execution paths~\cite{yuan2010sherlog}, reconstructed request flows from logs~\cite{zhao2014lprof}, and mined millions of stack traces to find performance bottlenecks~\cite{han2012stackmine}. In cloud operations, language models recommend root causes and mitigations for incidents~\cite{ahmed2023recommending,chen2024rcacopilot}, and RCAgent diagnoses incidents with a tool-using agent~\cite{wang2024rcagent}. COCA reconstructs execution paths from logs and code to explain the root causes of issues in distributed systems~\cite{li2025coca}, and DistDebug-Bench evaluates agents on human-labelled root causes of distributed-system bugs~\cite{jiang2026distdebug}. These systems explain incidents or diagnose services; none returns a ranked list of defective methods from a report and its logs, and none measures what the logs contribute to such a ranking.

\section{Approach}\label{sec:approach}
\begin{figure}[t]
\centering
\begin{tikzpicture}[font=\scriptsize, >={Stealth[length=4pt]}, node distance=0.5cm,
  box/.style={draw, rounded corners=2pt, align=center, inner sep=3pt},
  inp/.style={box, fill=black!6, minimum height=2.15cm, text width=1.55cm},
  opt/.style={box, dashed, text width=1.75cm},
  agt/.style={box, draw=blue!60!black, thick, fill=blue!7, minimum height=2.15cm, text width=1.75cm},
  res/.style={box, fill=black!6, minimum height=2.15cm, text width=1.55cm}]
\node[inp] (in) at (0,0) {Issue report\\[5pt] Runtime logs\\[5pt] Code snapshot};
\node[agt] (agent) at (4.45,0) {\textbf{Read-only coding agent}\\[4pt] searches the code with grep, find and sed};
\node[res] (out) at (6.95,0) {Module\\[5pt] Ranked methods\\[5pt] Explanation};
\node[opt] (anc) at (2.2,0.62) {\textbf{LogAnchor}\\ line $\to$ statement};
\node[opt] (tri) at (2.2,-0.62) {\textbf{Triage skill}\\ digest + procedure};
\draw[->] (in.east) -- (agent.west);
\draw[->, dashed] ([yshift=0.62cm]in.east) -- (anc.west);
\draw[->, dashed] (anc.east) -- ([yshift=0.62cm]agent.west);
\draw[->, dashed] ([yshift=-0.62cm]in.east) -- (tri.west);
\draw[->, dashed] (tri.east) -- ([yshift=-0.62cm]agent.west);
\draw[->] (agent.east) -- (out.west);
\node[box, draw=black!55, text=black!75, text width=4.6cm] (rr) at (3.45,-1.75) {Cheaper path: BM25 pool (+ anchors), one model call reranks it};
\draw[->, black!55] (in.south) |- (rr.west);
\draw[->, black!55] (rr.east) -| (out.south);
\end{tikzpicture}
\caption{The workflow. A read-only coding agent reads the report and the logs and searches the code snapshot. The dashed components prepare the logs for it and are the subject of RQ3 and RQ4; the reranking pipeline below is the cheaper retrieval-based alternative.}
\label{fig:pipeline}
\end{figure}
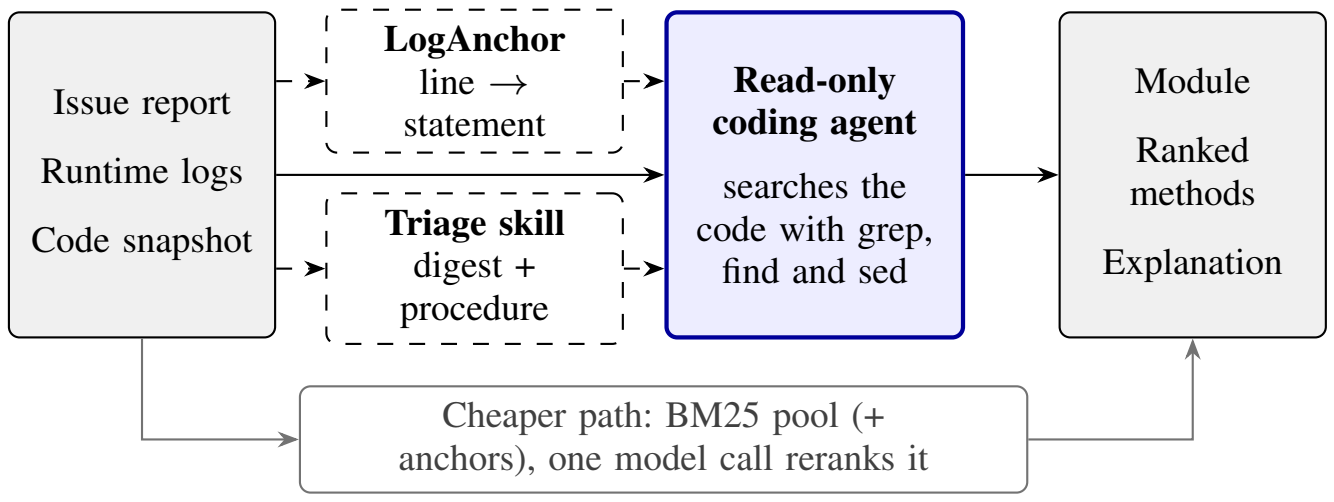

Our approach starts from the way an experienced engineer works. They read the report, pick a message from the logs and search the code for it. Then they read around it: who called this method, where this value came from, which component should have done the step that never happened. The line that printed the error is not their answer but a thread to pull. A read-only coding agent can work the same way, and it is the core of our workflow. It receives the report, the logs and the code as they were when the failure occurred, follows the threads it chooses, and returns the affected module, a ranked list of suspect methods and an explanation of the path from the symptom to its origin (Figure~\ref{fig:pipeline}).

If the engineer's thread begins at a log line, should we give the agent the other end of that thread, the statement in the code that printed each line? \tool{} does exactly this, using only the source code, and offers its anchors both to the agent and to a cheaper pipeline that only reranks a list of candidates. And what if there is no short list of pasted lines at all, but six thousand lines from a dozen services? Then the agent first needs what an engineer does in the first hour of an incident: separate the unusual from the routine, find the earliest event that went wrong, and walk back from there. Our log-triage skill writes this down as a digest of the bundle and a short procedure for the agent.

\subsection{Problem}
The input is a natural-language issue report, the runtime logs that come with it, and a snapshot of the source code before the fix. No failing test, execution trace, coverage or debugger state is available, as is the case when an issue is first reported. The output is the affected module, a ranked list of code regions at method and file level, and an explanation. The logs show where a failure became visible; the goal is the code where it began.

\subsection{A read-only coding agent}\label{sec:agent}
The defective code often lies far from the code that printed the log, in a caller, a callee or another component. A method that ranks a fixed list of candidates built around the log can only succeed if that list happens to contain the origin, so we let a model search the code base itself.

The agent is a general-purpose coding-agent client that runs a language model in a sandbox. The sandbox holds only the snapshot's source files, without version history, so the fix cannot be looked up; it includes the snapshot's test files, which cannot contain tests added by the fix (the agent read one in 100 of the 937 test bugs, with unchanged accuracy). The agent may run read-only shell commands such as \texttt{grep}, \texttt{find} and \texttt{sed}, but it cannot build, run or modify the code. When full logs come with the report, they are a file in the same folder, which the agent searches like the code. Its prompt gives the report and its log lines and describes the task, reminding the agent that the method that logged an error is often only where the symptom was detected. The prompt also fixes the form of the answer: a JSON object with the module, up to ten methods given by file and name, the log lines the agent found decisive, and an explanation of why its first method is the origin rather than the reporting site. The agent decides on its own what to search for; in practice it usually starts from the text of a log message and follows calls and data from there.

This workflow builds on current agent practice for issue localization~\cite{xia2024agentless,chen2025locagent} rather than a new search algorithm, and adds runtime logs to it. Our contribution is to measure how well it solves the task and what the logs contribute to it.

\subsection{Linking log lines to code}\label{sec:anchors}
The most direct way to use logs is to find where each line came from, and \tool{} does this from the source code alone. It extracts every logging call in the snapshot and reduces the call's message to the ordered fragments of literal text it contains, with variables and placeholders treated as gaps. A reported log line matches a statement when the statement's fragments appear in the line, in order, and cover at least 70\% of its literal characters and at least 12 of them, so that generic messages do not match everywhere. Across our benchmark, 69\% of the 7{,}151 log lines match a statement, and 85\% of the bugs have at least one matched line. The others come from third-party libraries, from statements that changed between the reporter's version and the snapshot, or from messages without literal text. We call the methods that contain matched statements the \emph{emitting methods}.

We give these anchors to two consumers. \agent{} is the agent of Section~\ref{sec:agent} (which we call the \emph{plain agent} when we compare the two) with the matched statements and the top emitting methods added to its prompt as suggested starting points, together with a warning that the root cause may lie elsewhere. \rerank{} is the cheaper alternative and the retrieval-augmented design the task invites. It builds a pool of 25 candidate methods by fusing, with reciprocal rank fusion~\cite{cormack2009rrf}, BM25~\cite{robertson2009bm25} over the report with the emitting methods and their immediate neighbours, the methods they call and those that mention them; the pool holds a fixed method for 73\% of the test bugs and a fixed file for 87\%, as does the BM25 top 25. A single model call then receives the report, the log lines, the matched statements and an excerpt of each candidate, and returns the module, a ranking of the candidates and an explanation. The same pipeline without anchors, BM25 candidates reranked by the same model, is our main retrieval baseline, LLM-BM25. It can only reorder what retrieval found.

\subsection{A log-triage skill for large bundles}\label{sec:skill}
A full log bundle from a distributed system can hold thousands of lines from many services. Most of them are routine, and the first error a reader meets is usually a late consequence of the fault. The skill prepares such a bundle in two parts.

The first part is a script that uses no model and no labels. It condenses the bundle into a short digest. The digest lists the unusual events, earliest first: warnings, errors and lines whose wording signals a problem, each reduced to a template with identifiers and numbers masked. Templates that also occur in at least half of the development runs of the same system are dropped as routine; the reference runs contain no labels and no test-set run. The digest then lists each distinct traceback once, with its frames mapped to files in the snapshot, and the lines of the first failing requests across all services, joined by their request identifiers.

The second part is a short procedure added to the agent's prompt. It asks the agent to start from the earliest unusual event rather than from the client's error, find the code that emitted that event, and trace backwards to the function that produced the bad value or skipped a step. A function that raises the error itself stays first in the ranking. The procedure thus turns the distinction between the reporting site and the origin into an explicit instruction. We developed the skill on one part of a dataset and froze it before testing it on the rest (Section~\ref{sec:protocol}).

\section{Evaluation Design}\label{sec:design}
Answering our four questions needs bugs that come with what an engineer actually receives: a report, its logs, the code as it was, and the knowledge of where the fault really was. The only public benchmark that pairs all four has 120 bugs~\cite{jiang2026distdebug}, too few to compare methods within the subsets of reports where they differ most. We therefore built a larger benchmark from real issue trackers, and complemented it with four existing datasets, each chosen for something our benchmark cannot show.

\subsection{\bench{}}
We drew the benchmark from five Apache Software Foundation projects with mature issue trackers and long histories: the four subprojects of Apache Hadoop (Hadoop Common, HDFS, YARN and MapReduce) and Apache Kafka, all tracked in Apache's JIRA. All construction rules were fixed in a script before any method ran. We started from every issue of type \emph{Bug} resolved as \emph{Fixed}. Issue text changes over time, and a late edit can quietly give the answer away, so we rebuilt each summary and description as it stood when the fix was committed, undoing every later edit recorded in the tracker's history (21 descriptions, 2\%, had been edited after the fix). Edits between filing and fix are kept: 421 descriptions and 294 titles changed in that window, most within minutes (median first edit five minutes after creation), and Section~\ref{sec:sens} reruns the main conditions on the text as first filed. Comments are never used, because they often discuss the fix. A report qualifies only if its text contains at least one runtime log line, recognised by a timestamp followed by a level, or by a level followed by a logger name; 11{,}714 fixed bugs had none. The fix is the first non-merge commit on the main branch that names the issue, skipping reverts, addenda and backports (335 bugs had none), and the snapshot is that commit's parent, the code as it was while the bug was live. The ground truth is the set of methods enclosing the lines that the fix changes in non-test source files, which we locate with tree-sitter\footnote{\url{https://tree-sitter.github.io}} parsers for Java and Scala; we keep fixes that touch one to five such files (125 fixes changed none, 44 more than five), and 43 bugs whose fix changes only fields or imports have file-level ground truth only.

The result is 1{,}205 bugs from 68 modules, reported between 2008 and 2026: Kafka 350, HDFS 307, YARN 300, MapReduce 125 and Hadoop Common 123. A report carries a median of two log lines (mean 5.9), and the fix touches a single file in 787 bugs (65\%) and a median of two methods. We split the bugs by a hash of the issue key into a development set of 232 bugs, used only to choose prompts and settings, and a test set of 973 bugs on which every result is computed; 937 of these have method-level ground truth.

Two properties of a report change how hard it is, and an average over all reports hides them. Two thirds of the reports (808, 67\%) paste a stack trace, although no execution information is assumed to exist when an issue is reported; we detect stack frames anywhere in the text, also when they are wrapped or embedded in a log line. Among the 397 reports without one, 169 (43\%) already name a fixed class in their prose, outside log lines and stack frames, because the reporter has diagnosed the bug. We therefore report results separately for these groups. We call the 181 test bugs whose reports have neither a stack trace nor a named class (176 with method-level ground truth) the \emph{hard} stratum: they offer only a description and log messages. We also examine \emph{non-crash} failures, the 271 test bugs with method-level ground truth whose reports show no stack trace and no exception name. The strata matter for comparisons with earlier studies: Chen et al.\ found that logged and fixed classes overlap in 73\% of bug reports with logs, counting stack traces~\cite{chen2021logsinbugreports}, whereas in our reports without a stack trace the fixed file is a class named in the log lines in only 49\%.

A fix commit is only a proxy for the root cause, so we measured how good a proxy it is. The authors read 25 randomly drawn bugs together with their fix diffs: every commit fixes the reported problem, but seven also refactor code around it. They then labelled every changed method of 50 hard bugs as root cause or incidental, from the report and the fix diff and without seeing any localizer's output: 147 of the 217 methods are root causes, and one fix was judged unrelated to its report, leaving 49 labelled bugs. Section~\ref{sec:sens} rescores the main results against these labels.

\subsection{Datasets beyond Apache}
\bench{} has two blind spots. Its reports carry only the lines their reporters chose to paste, and its ground truth comes from fixes rather than from people who studied the fault. Table~\ref{tab:data} lists the datasets we added to cover them.

DistDebug-Bench~\cite{jiang2026distdebug} supplies what our ground truth lacks. Its annotators located the root-cause code of each distributed-system bug instead of taking it from the fix, and we use its Java bugs from the four systems whose code we could rebuild. Three further datasets give the agent full logs instead of a few pasted lines, each in a different setting. Anduril~\cite{pan2024anduril} reproduced reported failures in five distributed systems and released the complete log of each reproduction. Bugs.jar~\cite{saha2018bugsjar} keeps, for each bug, the console output of its failing tests on the buggy version. The OpenStack fault-injection dataset~\cite{cotroneo2019bad} comes closest to a production incident. Its authors injected one fault at a time into the compute (Nova), storage (Cinder) and networking (Neutron) services of OpenStack while a fixed workload ran, and kept the logs of every service. There is no issue report, so the report we give is the workload's own error output, which is what a user would have seen; the ground truth is exact, the function into which the fault was injected. Finally, two settings built from \bench{} test whether the agent can still find a reporter's lines when they are buried in a bundle: we hide the reporter's lines among 200 lines from other reports of the same project, and we use the log files that reporters attached to 31 test issues.

\begin{table}[t]
\centering
\caption{Datasets, what each adds, and the research questions they serve. Log sizes are medians.}
\label{tab:data}
\setlength{\tabcolsep}{2.6pt}
\footnotesize
\resizebox{\columnwidth}{!}{\begin{tabular}{@{}llllrl@{}}
\toprule
Dataset & Report & Logs & Ground truth & Bugs & RQ \\
\midrule
\bench{} (ours) & issue at fix & 2 pasted lines & fix methods & 1{,}205 & 1--3 \\
Synthetic noise & prose only & lines + 200 others & fix methods & 176 & 4 \\
Real attachments & prose only & 2{,}021 lines & fix methods & 31 & 4 \\
DistDebug-Bench & issue & pasted (14 of 36) & human labels & 36 & 2 \\
Anduril & issue & 2{,}098 lines & fix methods & 24 & 4 \\
Bugs.jar & issue & 304 lines (tests) & patch methods & 145 & 4 \\
OpenStack & client error & 5{,}936 lines & injected function & 480 & 4 \\
\bottomrule
\end{tabular}}
\end{table}

\subsection{Baselines, models and protocol}\label{sec:protocol}
We compare the agent with what an engineer or a tool builder would reach for today. The classic baseline is BM25 retrieval over the whole report~\cite{robertson2009bm25,zhou2012buglocator}; the model-based baselines are the reranking pipelines of Section~\ref{sec:anchors}, LLM-BM25 and \rerank{}. Two published tools complete the comparison. For Agentless~\cite{xia2024agentless}, we ported the localization stages of its multilingual version~\cite{zan2025multiswebench} to our snapshots with its released prompts and our primary model, and on the hard bugs we also ran it with its embedding retrieval. For Pathidea~\cite{chen2022pathidea}, we rebuilt its file rankings from the per-bug scores its authors released, which cover 260 of our test bugs. LLM4FL~\cite{rafi2024llm4fl} requires failing tests and coverage, which this setting rules out, so it cannot be run here. A model that sees only the report and no code serves as a reference for how much can be guessed from memory alone.

All main runs use GPT-6 Luna (reasoning effort medium, default sampling), in a read-only sandbox without network access, and every command the agent issues is logged; the five commands flagged as possibly reaching outside the snapshot were search patterns that stayed inside it. To see whether our conclusions depend on one model, we repeated the key comparisons with two other model families, Gemini 3.8 Flash and Claude Opus 5.5. Prompts and settings were chosen on the development set alone.

Every main comparison was written down, together with the hashes of its scripts, in a time-stamped log before it ran on test data. When a result led us to a further experiment, we fixed that experiment in the same way before running it, and we mark the remaining analyses as \emph{post hoc}. The log-triage skill was developed on 150 of the OpenStack faults and frozen before it ran on the other 330.

We report Acc@$K$, the share of bugs whose first $K$ ranked methods or files include a ground-truth item, together with Recall@$K$ and MRR. For the module output, we report whether the stated module matches a fixed module, exactly or as a path prefix. Differences between two methods are tested with a paired bootstrap over bugs (5{,}000 resamples), and we give 95\% intervals without correction for the number of comparisons; differences are computed before rounding.

\section{Results}\label{sec:results}
\begin{table*}[t]
\centering\footnotesize
\caption{Localization on the test set. F: file level, M: method level; method-level metrics use the bugs with method ground truth (937, 309 and 176). Values within 0.01 of the best per column in bold. The first block uses no language model: Symptom-first ranks the classes named in the log lines, Symptom+stack puts stack frames first, Statement-first ranks the methods that printed the lines, and Fused is \rerank{}'s candidate ranking. The agents list a median of two methods, so their @5 columns cover fewer guesses.}
\label{tab:main}
\setlength{\tabcolsep}{3.2pt}
\begin{tabular}{lrrrrrrrrrrrr}
\toprule
 & \multicolumn{4}{c}{All (n=973)} & \multicolumn{4}{c}{No stack (n=316)} & \multicolumn{4}{c}{Hard: no stack, class not named (n=181)} \\
\cmidrule(lr){2-5}\cmidrule(lr){6-9}\cmidrule(lr){10-13}
Method & F@1 & F@5 & M@1 & M@5 & F@1 & F@5 & M@1 & M@5 & F@1 & F@5 & M@1 & M@5 \\
\midrule
Symptom-first & 0.28 & 0.38 & 0.03 & 0.04 & 0.40 & 0.50 & 0.06 & 0.06 & 0.37 & 0.46 & 0.05 & 0.06 \\
Symptom+stack & 0.39 & 0.63 & 0.18 & 0.31 & 0.40 & 0.50 & 0.06 & 0.06 & 0.37 & 0.46 & 0.05 & 0.06 \\
Statement-first & 0.25 & 0.33 & 0.16 & 0.21 & 0.37 & 0.46 & 0.27 & 0.33 & 0.31 & 0.41 & 0.20 & 0.28 \\
BM25 & 0.41 & 0.74 & 0.24 & 0.47 & 0.50 & 0.77 & 0.33 & 0.52 & 0.38 & 0.68 & 0.25 & 0.40 \\
BM25-no-log & 0.43 & 0.71 & 0.24 & 0.44 & 0.47 & 0.75 & 0.27 & 0.47 & 0.28 & 0.63 & 0.17 & 0.34 \\
Fused (no LLM) & 0.37 & 0.68 & 0.25 & 0.51 & 0.51 & 0.76 & 0.35 & 0.58 & 0.44 & 0.67 & 0.30 & 0.49 \\
\midrule
LLM-report-only & 0.67 & 0.86 & 0.39 & 0.55 & 0.67 & 0.82 & 0.31 & 0.43 & 0.51 & 0.71 & 0.19 & 0.31 \\
LLM-BM25 & 0.68 & 0.85 & 0.49 & 0.69 & 0.70 & 0.83 & 0.51 & 0.68 & 0.57 & 0.71 & 0.40 & 0.57 \\
\rerank{} & 0.69 & 0.85 & 0.49 & 0.68 & 0.70 & 0.85 & 0.51 & 0.69 & 0.58 & 0.76 & 0.40 & 0.59 \\
\midrule
Read-only agent & \textbf{0.76} & \textbf{0.88} & \textbf{0.58} & \textbf{0.77} & \textbf{0.76} & 0.87 & \textbf{0.60} & \textbf{0.77} & 0.67 & 0.80 & 0.53 & 0.66 \\
\agent{} & \textbf{0.76} & \textbf{0.88} & \textbf{0.59} & \textbf{0.77} & \textbf{0.77} & \textbf{0.89} & \textbf{0.61} & \textbf{0.77} & \textbf{0.69} & \textbf{0.83} & \textbf{0.55} & \textbf{0.68} \\
\bottomrule
\end{tabular}
\end{table*}

\begin{table*}[t]
\centering\footnotesize
\caption{Further metrics on the test set. MRR: mean reciprocal rank; R@5: share of ground-truth methods in the top five; Mod@1: the top-ranked file lies in a fixed module; Mod st.: the module named by the model matches a fixed module (exactly or as a path prefix).}
\label{tab:metrics}
\setlength{\tabcolsep}{4pt}
\begin{tabular}{lrrrrrrrrrr}
\toprule
 & \multicolumn{5}{c}{All} & \multicolumn{5}{c}{No stack} \\
\cmidrule(lr){2-6}\cmidrule(lr){7-11}
Method & F MRR & M MRR & M R@5 & Mod@1 & Mod st. & F MRR & M MRR & M R@5 & Mod@1 & Mod st. \\
\midrule
Symptom-first & 0.32 & 0.04 & 0.03 & 0.64 & -- & 0.44 & 0.06 & 0.05 & 0.72 & -- \\
Symptom+stack & 0.49 & 0.24 & 0.21 & 0.71 & -- & 0.44 & 0.06 & 0.05 & 0.72 & -- \\
Statement-first & 0.28 & 0.18 & 0.14 & 0.55 & -- & 0.41 & 0.29 & 0.21 & 0.61 & -- \\
BM25 & 0.56 & 0.35 & 0.32 & 0.77 & -- & 0.63 & 0.42 & 0.36 & 0.80 & -- \\
BM25-no-log & 0.56 & 0.34 & 0.31 & 0.75 & -- & 0.59 & 0.36 & 0.32 & 0.78 & -- \\
Fused (no LLM) & 0.51 & 0.37 & 0.36 & 0.72 & -- & 0.62 & 0.46 & 0.41 & 0.79 & -- \\
\midrule
LLM-report-only & 0.75 & 0.46 & 0.37 & 0.88 & -- & 0.74 & 0.36 & 0.27 & 0.89 & -- \\
LLM-BM25 & 0.76 & 0.58 & 0.50 & 0.90 & 0.90 & 0.76 & 0.58 & 0.49 & 0.91 & 0.91 \\
\rerank{} & 0.76 & 0.57 & 0.49 & 0.90 & 0.89 & 0.77 & 0.59 & 0.51 & 0.90 & 0.89 \\
\midrule
Read-only agent & 0.82 & 0.66 & 0.54 & 0.93 & 0.92 & 0.81 & 0.68 & 0.52 & 0.92 & 0.92 \\
\agent{} & 0.82 & 0.67 & 0.54 & 0.93 & 0.93 & 0.83 & 0.68 & 0.52 & 0.94 & 0.93 \\
\bottomrule
\end{tabular}
\end{table*}

\subsection{RQ1: Where does the root cause lie?}\label{sec:rq1}
Figure~\ref{fig:fixvs} places every fix in \bench{} relative to the code that printed the reported log lines. The logging method is the single most likely place for the fix: it holds a fixed method in 32\% of the reports that carry only log lines. Yet it is a minority. In those log-only reports (log lines but no stack trace) where we can trace a line to its printing statement, the fix lies outside the logging method in 61\% of the cases: in the same file, in a caller or callee, elsewhere in the same module, which holds about two thirds of all fixes, or in another module altogether. A tool that jumps to the logging statement therefore sends the engineer to the right neighbourhood but usually to the wrong house; ranking the methods that printed the reported lines finds the fix in 72\% of the cases where it is there, and by construction in none of the others.

\begin{figure}[t]
\centering
\includegraphics[width=\columnwidth]{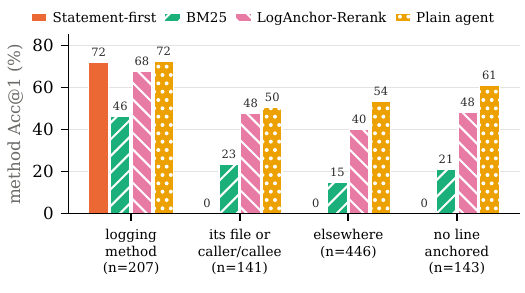}
\caption{Method Acc@1 on the test set by where the fix lies relative to the code that printed the reported log lines (``plain agent'': the read-only agent without anchors).}
\label{fig:origin}
\end{figure}

Whether a localizer reaches the origin depends on whether it can leave the logged code. In 257 of the 937 test bugs, none of the 25 methods that retrieval places in the reranker's candidate list is a fixed one. There the reranker cannot succeed, while the agent, which searches the code itself, ranks a fixed method first in 40\% of them. Where the list does hold a fixed method (680 bugs), the two are level: the reranker ranks one first in 67\%, the agent in 65\%. The agent's lead thus lies entirely in finding code outside the list (post hoc), and a longer list closes little of it: with 50 candidates instead of 25, LLM-BM25 gains two points and the agent still leads by seven ($+0.07$, $[+0.03,+0.10]$, pre-specified). Figure~\ref{fig:origin} shows the same by fix location: when the fix is in the logging method, the agent and the reranker are close (0.72 and 0.68), and when the fix lies elsewhere in the module or in another module, the agent leads by 8 to 18 points. The gap also holds for failures that do not crash. On the 271 test bugs whose reports show neither a stack trace nor an exception name, the agent ranks a fixed method first in 61\% against 51\% for the reranker (post hoc; $+0.10$, $[+0.04,+0.16]$).

\answer{RQ1}{The log shows where a failure was detected, not where it began. In most log-only reports the fix lies outside the method that printed the log. Methods that rank a fixed list built around the log cannot reach many of these fixes; an agent that searches the code reaches them, including for failures that do not crash.}

\subsection{RQ2: How well does the workflow localize root causes?}\label{sec:rq2}
Table~\ref{tab:main} compares all methods on the 973 test bugs. Text retrieval alone ranks a fixed method first in about a quarter of the cases. A model that reranks 25 retrieved candidates doubles this: LLM-BM25 and \rerank{} both reach 49\%. The read-only agent is the strongest method we measured. It ranks a fixed method first for 58\% of the bugs ($+0.10$, $[+0.06,+0.13]$, over the anchored reranker) and among its first three for 75\%, against 63\% (post hoc). The margin is largest in the hard stratum, where the report has no stack trace and does not name the faulty class: 0.53 against 0.40 ($+0.13$, $[+0.04,+0.21]$). The agent's stated module contains the fix in 92\% of the cases, and Table~\ref{tab:metrics} shows that MRR, Recall@5 and module accuracy give the same order. The agent costs more than a single model call: a median of three commands, 22~s and about 95{,}000 input tokens per bug, against 7.8~s and 22{,}000 input tokens for a reranker call (7 of whose 973 replies, 0.7\%, could not be parsed and fell back to the candidate order).

Much of the file-level accuracy of every model comes from reading the report. Given the report and no code at all, the model places a fixed file first in 67\% of the cases, within two points of the reranker, because 80\% of the reports name a fixed class somewhere in their text. Reading the code is what matters at method level, where the reranker gains nine points over the report alone ($[+0.06,+0.13]$), and in the hard stratum, where it gains 22 ($[+0.13,+0.30]$). This is why we report method-level accuracy, and the hard stratum, as the main measures.

The agent also improves on the published baselines as we could run them (Table~\ref{tab:published}). Our port of Agentless's localization ranks a fixed method first in 43\% of the test bugs, 16 points below the agent ($[+0.13,+0.19]$); on the hard bugs, adding Agentless's embedding retrieval raises it from 28\% to 34\%, still 19 points below the agent ($[+0.11,+0.27]$). Pathidea's released scores cover 260 of our test bugs and rank files; there, adding its log and path scores to BM25 gives 47\% at file level, against 45\% for BM25 alone and 79\% for the agent. Our rebuild of Pathidea is within four points of its published accuracy on its own bugs, so the gap is not an artefact of the rebuild.

\begin{figure}[t]
\centering
\includegraphics[width=\columnwidth]{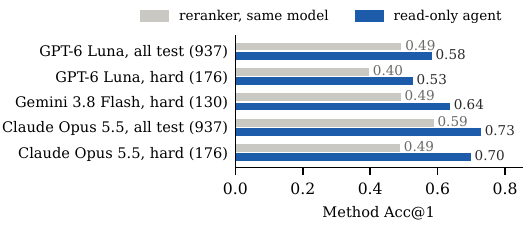}
\caption{The agent's lead with three model families: method Acc@1 of the read-only agent and of the same model reranking a BM25 list, on the same bugs. The agent setup also differs across rows.}
\label{fig:families}
\end{figure}

The ranking does not depend on one model (Figure~\ref{fig:families}). With Gemini 3.8 Flash, on a random 130 of the hard bugs that its quota allowed, the agent ranked a fixed method first in 64\% against 49\% for the same model as a reranker ($+0.15$, $[+0.05,+0.25]$), at a median of 35 tool calls and four minutes per bug. In a second agent setup, the same model often stopped before answering (16 of 56 bugs) and did not beat its reranker. With Claude Opus 5.5, the agent reached 73\% against 59\% on all 937 test bugs ($+0.14$, $[+0.10,+0.18]$) and 70\% against 49\% on the hard ones, at a median of nine model calls, 31~s and \$0.09 per bug. Since the agent setup also differs across models, we read these runs as checks that the agent's lead holds, not as a ranking of vendors. Nor does the ranking depend on using fixes as ground truth. On the 36 DistDebug-Bench bugs, whose root causes were located by annotators, the agent ranks a labelled method first in 50\% and among three in 67\%, LLM-BM25 in 39\% and 47\% ($+0.11$, $[-0.08,+0.31]$, at rank one; $+0.19$, $[+0.06,+0.33]$, at three) and BM25 in 25\% and 36\%. Only 14 of these 36 reports carry log lines; six of the bugs are also in \bench{}, and for all six our fix-based ground truth contains every labelled root-cause method.

The third output is an explanation. The authors compared the explanations of the agent and the reranker with the fix diff on 30 test bugs, shown side by side in random order without the method's name: the agent's account matched the fix fully in 15 cases, partly in 12 and not in 3, the reranker's in 13, 14 and 3. Explanations are thus fully right about as often as the top-ranked method is. A typical one reads as follows. KAFKA-10268 reports that deleting a dynamic retention setting had no effect. The agent cited configuration events from the attached log that the reporter had not pasted, ranked \texttt{DynamicLogConfig\#reconfigure}, the fixed method, first, and explained that the new defaults start from the current ones and are overwritten only by keys present in the new configuration, so a deleted key keeps its old value. The class that printed the reported lines is not in its answer.

\answer{RQ2}{A read-only coding agent returns the affected module, a ranked list of methods and an explanation from a report, its logs and the code. It is the most accurate method we measured, ahead of retrieval with model reranking, Agentless and Pathidea, and its lead holds with three model families and, among the first three candidates, against human root-cause labels.}

\begin{table}[t]
\centering
\caption{Published baselines as we could run them. Pathidea is rebuilt from its released scores (file level, the 260 test bugs they cover); Agentless is ported to our snapshots (method level).}
\label{tab:published}
\setlength{\tabcolsep}{4pt}
\footnotesize
\begin{tabular}{@{}lrr@{}}
\toprule
Method & Acc@1 & Acc@5 \\
\midrule
\multicolumn{3}{@{}l}{\emph{260 bugs in Pathidea's data, file level}} \\
Pathidea (rebuilt) & 0.36 & 0.69 \\
BM25 over the report & 0.45 & 0.75 \\
Pathidea scores added to BM25 & 0.47 & 0.84 \\
Read-only agent & 0.79 & 0.88 \\
\midrule
\multicolumn{3}{@{}l}{\emph{937 test bugs, method level}} \\
Agentless port & 0.43 & 0.61 \\
LLM-BM25 & 0.49 & 0.69 \\
Read-only agent & 0.58 & 0.77 \\
\midrule
\multicolumn{3}{@{}l}{\emph{176 hard bugs, method level}} \\
Agentless port & 0.28 & 0.44 \\
Agentless with embedding retrieval & 0.34 & 0.53 \\
LLM-BM25 & 0.40 & 0.57 \\
Read-only agent & 0.53 & 0.66 \\
\bottomrule
\end{tabular}
\end{table}

\subsection{RQ3: Do log lines and links to their source help?}\label{sec:rq3}
\begin{figure}[t]
\centering
\includegraphics[width=\columnwidth]{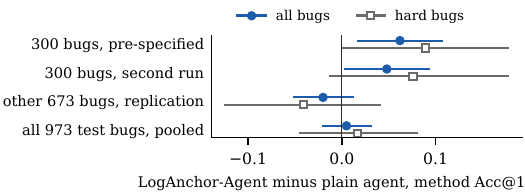}
\caption{\agent{} minus the plain agent (the read-only agent without anchors), method Acc@1 with 95\% intervals. The 300-bug comparison was pre-specified; the other 673 bugs were run afterwards with unchanged scripts, and the second run on the 300 bugs was added after that.}
\label{fig:anchors}
\end{figure}

If the agent's strength lies in searching the code, a natural way to help it is to hand it the result of the first search an engineer would make: the statement that printed each log line. \tool{} does this, and it gave no detectable gain. For the reranker, \rerank{} and LLM-BM25 tie at 49\% (difference $-0.01$, $[-0.03,+0.02]$); their candidate lists share only 15 of 25 methods on average, but each holds a fixed method in 73\% of the cases, and removing the matched statements from the prompt while keeping the list fixed changes accuracy by less than a point. The same holds with Gemini 3.8 Flash on the hard bugs (48\% and 47\%, $[-0.04,+0.06]$). For the agent, the comparison was pre-specified on 300 test bugs sampled before any test run (150 per stack stratum), where \agent{} led the plain agent by six points ($+0.06$, $[+0.02,+0.11]$). On the other 673 test bugs, run afterwards with the same scripts, the difference was $-0.02$. Pooled over all test bugs it is $+0.005$ ($[-0.02,+0.03]$), which rules out an average gain above three points (Figure~\ref{fig:anchors}); \agent{} found no resolvable method in 14 bugs and the plain agent in 7, and these count as misses. The gain is reproducible on the first sample, where a second run of both agents (post hoc) gave $+0.05$, but absent on new bugs; the difference between the samples exceeds run noise and has no cause we could find in anchoring rates, leakage, project mix or age. The anchors did change how the agent explained itself: its explanations named the printing code more often (70\% against 58\%, post hoc).

The log lines themselves add little to a model either. On the hard bugs, the plain agent without any log line ranked a fixed method first in 52\%, and with the lines in 50\% in the same paired run, where the main run had given 53\% ($-0.02$, $[-0.10,+0.05]$); the interval excludes a gain above five points. The agent did as well without the lines even where a log line names the fixed class (0.61 and 0.60, $n=84$, post hoc), and on the 70 of these reports whose first-filed text differs, the lines changed accuracy by $+0.04$ ($[-0.07,+0.16]$). The agent does use the lines when it has them: in 62\% of the cases (post hoc) one of its first commands searches the code for the text of a reported log message. A plausible reason for the missing gain is that reporters describe in prose what their pasted lines show, so a model that reads the prose and searches the code learns the same thing; the prose left after removing the lines repeats a median 15\% of the log words, so little of their wording survives, though a paraphrase may keep their meaning. The lines matter for retrieval. Without them, BM25 loses a third of its accuracy on these reports (0.25 to 0.17). BM25 over the whole report already performs a crude anchoring, because the literal text of a log line matches the string literals of the statement that printed it: its top 25 contains the best-matching emitting method in 74\% of the anchored test bugs. In a pre-specified end-to-end run without the log lines, LLM-BM25's candidate list held a fixed method in 53\% instead of 61\% of the hard bugs, so its accuracy among the first five fell from 0.58 to 0.48 ($[+0.03,+0.17]$), while its first rank did not change detectably (0.40 with the lines, 0.36 without, $[-0.03,+0.10]$). Post hoc, this loss comes from log lines that name the fixed class: in the 92 hard bugs where neither the prose nor a log line names it, accuracy among the first five is 0.37 with and 0.39 without the lines.

\answer{RQ3}{Linking log lines to the statements that printed them did not make either the reranker or the agent detectably more accurate on average: a gain for the agent on the pre-specified sample did not replicate on new bugs, and the pasted log lines themselves added no detectable accuracy for a model that reads the report and searches the code. Their value lies in retrieval: they bring the fix into the candidate list of a keyword search.}

\subsection{RQ4: When do full logs help?}\label{sec:rq4}
\begin{figure}[t]
\centering
\includegraphics[width=\columnwidth]{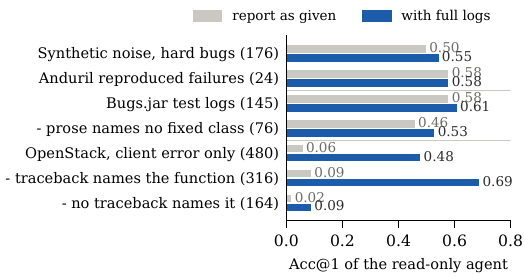}
\caption{What full logs add to the read-only agent, by how much the report already says: top-1 accuracy at method (function) level with the report as given and with the full logs. The OpenStack faults are split by whether a traceback in the logs names the injected function.}
\label{fig:logs}
\end{figure}

The reports in \bench{} are written by people who have already read the logs. Figure~\ref{fig:logs} turns to settings where the agent receives whole log bundles instead, ordered by how much the report already says. When the report was written by someone who had read the logs, a large bundle neither helps nor hurts. With the reporter's lines hidden among 200 others, the agent still found them: it quoted at least one as decisive in 150 of the 176 hard bugs, 329 of the 397 lines it quoted were the reporter's, and it ranked a fixed method first in 55\%, against 50\% with the lines pasted. An index that anchors every line of the bundle to its printing statement changed this by $-0.01$ ($[-0.07,+0.05]$, pre-specified). Given the full logs of the 24 reproduced failures, with a median of 2{,}098 lines, it localized the same 14 bugs as from the reports alone, and 94 of the 98 lines it quoted occur verbatim in the logs (fifteen of these reports name the fixed class in their prose; on the other nine the agent localized three, with or without the logs); the 31 real attached log files are too few to show a difference.

When the report says less, the logs start to matter. On 145 Bugs.jar bugs, the failing-test logs changed top-1 accuracy little overall (61\% against 58\%, $+0.03$, $[-0.02,+0.10]$), but where the prose names no faulty class they raised accuracy among the first three from 57\% to 67\% ($+0.11$, $[+0.01,+0.20]$). Given the report alone, the agent led LLM-BM25 on these bugs (0.58 against 0.43, $+0.15$, $[+0.07,+0.23]$), and 505 of the 530 lines it quoted occur verbatim in the test logs. Test logs are a friendly case, though: unit-test names often point at the class under test, and 40 of the 145 logs name a fixed class. When the report says almost nothing, the logs are decisive. In the OpenStack dataset, where the report is only the workload's error output, the agent ranked the injected function first for 6\% of the 480 failures from the report alone and for 48\% with the service logs, a median of 5{,}936 lines ($+0.42$, $[+0.37,+0.46]$); it named the right file for 61\% against 19\%. The 150 failures of the pre-specified run and the other 330 agree (8\% to 51\% and 6\% to 47\%), and 1{,}858 of the 2{,}099 log lines the agent quoted (89\%) occur verbatim in the logs; the rest are paraphrased or truncated. The gain comes almost entirely from tracebacks. In the 316 bundles whose tracebacks name the injected function, accuracy rose from 9\% to 69\%; in the other 164 it rose only from 2\% to 9\%, although the right file was found more often (7\% to 29\%). Reading tracebacks is not all the agent does, however. A model-free baseline that ranks the in-project frames of every traceback in time order, innermost first, places the injected function first in 35\% of the 480 failures, against 48\% for the agent ($+0.13$, $[+0.09,+0.18]$, post hoc); the agent leads also where a traceback names the function (0.69 against 0.53).

These 164 failures, where the logs show a symptom but no frame that points at the fault, are where the triage skill is meant to help. We developed it on the first 150 OpenStack failures, froze it, and ran it on the other 330. Against the agent with the same logs, top-1 accuracy did not change (46\% and 47\%, $[-0.05,+0.04]$), but the injected function was among the first three more often, 65\% against 59\% ($+0.05$, $[+0.02,+0.09]$), most of all where the logs do not name it: there the function was among three in 29\% against 23\% ($+0.06$, $[-0.01,+0.14]$) and the right file in 54\% against 45\% ($+0.09$, $[+0.01,+0.18]$). The agent also used a quarter fewer input tokens, because it read the digest before the raw bundle. The split is by experiment, so 150 of the 330 test faults lie in functions that were also injected in the development set; on the other 180 the gain among the first three is the same ($+0.06$, $[-0.01,+0.12]$, post hoc).

\answer{RQ4}{Our observations are consistent with logs helping in proportion to what the report leaves out: with reports written after reading the logs they add nothing measurable, and with a report that shows only the client's error they raise top-1 accuracy from 6\% to 48\%. Most of that gain comes from server-side tracebacks that name the faulty function. On held-out failures, a log-triage skill puts the fault among the first three more often, most of all at file level where no traceback names it, but localization there remains largely unsolved.}

\subsection{Sensitivity and contamination}\label{sec:sens}
\textbf{Report as first filed.} Our reports are reconstructed as they stood at the fix. We rebuilt the text as it stood at filing for the 408 test bugs whose text changed between filing and fix and that still had a log line when filed (59 others had none and are excluded; in 8, a fixed class was named only after filing). On these bugs method Acc@1 falls from 0.52 to 0.48 for both rerankers and from 0.27 to 0.26 for BM25, and a pre-specified rerun of the agent moved it from 0.61 to 0.59 ($-0.02$, $[-0.06,+0.02]$, 394 bugs), with its lead over LLM-BM25 intact ($+0.12$, $[+0.07,+0.17]$). Early edits help the models a little and leave the comparison unchanged.

\textbf{Root-cause labels.} Scoring against only the root-cause methods of the 49 labelled hard bugs lowers method Acc@1 by up to six points (\agent{} 0.57 to 0.53, plain agent 0.49 to 0.43, \rerank{} 0.33 to 0.31, LLM-BM25 unchanged at 0.35, BM25 0.16 to 0.14) and leaves the order unchanged.

\textbf{Developer-stated causes.} No method sees the issue comments, so we also took the cause from the developers' own words. In 172 test bugs a comment contains an explicit cause sentence (``the root cause is \ldots''); the authors judged that a cause is actually stated in 109 of them and that at least one changed method addresses it in 102, which we score. By the developers' account, 149 of the 319 changed methods in these bugs (47\%) are incidental, and in 12 bugs the stated cause lies at least partly in code the fix did not change. Scored against the methods that hold the stated cause, every method loses up to eight points and the order is unchanged: \agent{} 0.44 (0.50 against the fix), plain agent 0.36 (0.44), the report-only model 0.34 (0.37), LLM-BM25 0.31 (0.34), \rerank{} 0.30 (0.34) and BM25 0.13 (0.16). At this size the plain agent's lead over the reranker is not resolved ($+0.06$, $[-0.04,+0.16]$). The fix-commit ground truth thus overstates absolute accuracy, while the observed order of the methods is unchanged.

\textbf{Contamination.} A model may have seen these projects, and even their fixes, during training. Given only the report and no code, our primary model still ranks a fixed file first in 19\% of the 193 reports that never name a fixed class, and among its first five in 45\%, so some knowledge of the projects is likely. In a pre-specified probe, given only an issue key it placed a fixed file first in 1\% of the cases, no better than when scored against other bugs of the same project (2\%), so it does not recall fixes by their keys; given only the title it did so in 40\%, against 67\% with the whole report. Titles often name the component, so this narrows but does not rule out memorization. The agent issued no command that searched for an issue key or a commit hash, and its accuracy on the 38 issues fixed in 2025 or later does not fall (0.61, against 0.59 before 2020). The OpenStack and Bugs.jar logs are unlikely to have been paired with their faults in any training data, and they show the same picture.

\section{Discussion}\label{sec:discussion}
\subsection{Implications for practitioners}
\textbf{Treat the logging statement as a lead, not an answer.} The method that printed the error is the single most likely place for the fix, but in most log-only reports the fix is elsewhere. Triage tools that jump straight to the logging statement should present it as a starting point and show what feeds it: its callers, the values it reports, and the component that should have acted before it.

\textbf{Let a model search the code.} A read-only coding agent was the most accurate option we measured, and it needs no build, tests or traces. Its advantage comes from leaving the candidate list, since about a quarter of the fixes never reach a 25-method list. Where latency or cost matters more, a single model call that reranks a BM25 list is a reasonable fallback: it answers in a few seconds and is right about half the time, but it should be fed the whole report, log lines included, because the lines are what bring the fix into its list.

\textbf{Collect the logs the reporter cannot see.} Pasting a few log lines into an issue helps keyword search but adds little for a model that reads the report and the code, because the reporter usually describes the same thing in words. The logs that changed the outcome were the ones no reporter sees: server-side records, above all the tracebacks that name the functions on the failure path. For teams deciding which logs to keep and attach to incident tickets, full server-side traces with stack frames are worth more than longer message logs.

\textbf{When nothing points at the fault, condense and trace backwards.} Where the logs show a symptom but no frame of the faulty code, accuracy stays low for every method we tried. Giving the agent a digest of the unusual events and asking it to walk back from the earliest one did not change its first answer, but it put the fault among its first three candidates more often, at lower cost. This is the part of the problem we consider open.

\textbf{Evaluate on the hard reports.} Stack traces and diagnosed reports inflate averages; tools should be measured on reports without them, and on the text as first filed.

\subsection{Threats to validity}
\textbf{Construct validity.} In \bench{} the ground truth is the code the fix changed, which can include incidental edits and can miss a cause the developers fixed elsewhere. Our checks with root-cause labels, developer-stated causes and DistDebug-Bench's human labels all kept the order of the methods, but they cover between 36 and 102 bugs. The root-cause labels, the developer-stated causes and the explanation ratings were made by the authors, not by independent raters. Acc@$K$ credits a method by file and name, and the agents list fewer methods than the rerankers, so their top-five figures cover fewer guesses.

\textbf{Internal validity.} The main results use one model, with default sampling and mostly one run per condition; repeated runs moved accuracy by up to three points. The checks with two other model families support the agent's lead, but the agent setup also differs across them. Prompts were chosen on the development set, and the anchor presentation was checked only for format; a prompt that asks the agent to trace the origin explicitly scored below the plain prompt on the development set (0.58 against 0.62) and was not run on test data. We tested candidate lists of 25 and 50 methods, not longer ones. Training-data exposure cannot be ruled out for the Apache projects, although our probes found no sign that the model recalls the fixes; prior knowledge of these code bases may also reduce what pasted log lines add, a confound the injected OpenStack faults do not share.

\textbf{External validity.} \bench{} covers five Java and Scala projects of one foundation, and its reports carry only a few log lines each. Our evidence on full log bundles comes from smaller sets with their own limits: the Anduril and Bugs.jar logs come from test harnesses, the synthetic bundles hide the reporter's lines among lines from other reports, and the OpenStack faults were injected by researchers rather than introduced by developers, with reports that are a workload's error output rather than text a person wrote. Injected faults tend to surface close to where they were injected, which favours tracebacks. The pattern we draw across datasets, that logs help in proportion to what the report leaves out, is an observation over datasets that also differ in system, language and kind of fault, not a controlled comparison. Industrial bundles may be larger, noisier and formatted differently.

\textbf{Conclusion validity.} We report many subsets with per-comparison 95\% intervals that are not corrected for multiple comparisons, so a single interval that barely excludes zero is weak evidence; results that were not fixed in advance are marked post hoc. Agentless was ported rather than rerun with its own pipeline, Pathidea was rebuilt from its released scores, and LocAgent, which targets Python repositories, was not run, so the baseline numbers need not match the original tools'.

\section{Conclusion and Future Work}\label{sec:conclusion}
Logs show where a failure was detected; the fix is usually elsewhere. A read-only coding agent that searches the code was the most accurate localizer we measured. For it, pasted log lines and links to their printing statements added no detectable accuracy, while full logs added much when the report showed only the client's error, almost all of it through tracebacks. Faults that no traceback points at remain the open problem; a log-triage skill helped there among the first three candidates, not at the first rank. We release \bench{}, the skill, all scripts and all runs so that others can test these findings on industrial logs.

Three directions follow. First, the pattern across datasets should be tested in a controlled way, on the same bugs: remove the report's prose step by step while keeping the full logs, and measure when the logs start to matter. Second, for failures without a pointing traceback, the triage skill could compare the failing run with healthy runs of the same workload and follow a request across services. Third, the workflow should be evaluated with engineers on industrial incidents, where what matters is whether the explanation saves them time.

\smallskip\noindent\textbf{Data availability.} \bench{}, all scripts and all runs: \url{https://anonymous.4open.science/r/logloc-apache-artifact-38B3}. Logs without a licence for redistribution (Anduril, Bugs.jar, OpenStack) are rebuilt by scripts.

\smallskip\noindent\textbf{Use of generative AI.} The methods we evaluate run on GPT-6 Luna, Gemini and Claude Opus 5.5. AI assistants helped write code and edit text; the authors checked all of it and take full responsibility for the paper.

\bibliographystyle{IEEEtran}
\bibliography{refs}
\end{document}